\documentclass[10pt,conference,english,twocolumn]{IEEEtran} % conference two column
\IEEEoverridecommandlockouts

\usepackage{babel}
\setlocalecaption{english}{table}{TABLE}
\usepackage[babel]{microtype}
\usepackage{csquotes}
\usepackage{eso-pic} 
\usepackage[T1]{fontenc}
\usepackage[largesc]{newtxtext}
\usepackage{newtxtt} % matching monospaced font

\usepackage[svgnames]{xcolor}
\usepackage{graphicx}
\usepackage{tikz}
\usepackage{pgfplots}

\usepackage{tabularx}
\usepackage{booktabs}

\usepackage{mathtools}
\usepackage{amsfonts}
\usepackage{amssymb}
\usepackage{amsthm}
\usepackage{bm}
\usepackage{siunitx}
\usepackage{dsfont}

\usepackage[math]{blindtext}

\usepackage[backend=biber,url=false,style=ieee,bibstyle=ieee-proc,dashed=false,isbn=false,doi=false]{biblatex}
\usepackage{hyperref}
\hypersetup{
	pdfauthor={Diana P. M. Osorio, Kelvin Arana, Karl-Ludwig Besser},
	pdftitle={Optimizing Synthetic Wideband Channels for High-Resolution Sensing},
	pdflang={en-US},
	bookmarksnumbered=true,
	colorlinks=true,
	allcolors=.,
	urlcolor=MidnightBlue,
}

\usepackage[acronyms,nomain,xindy,nowarn]{glossaries}
\makeglossaries
\newacronym{5g}{5G}{Fifth-Generation Wireless Systems}
\newacronym{6g}{6G}{sixth-generation wireless systems}
\newacronym{ai}{AI}{artificial intelligence}
\newacronym{af}{AF}{ambiguity function}
\newacronym{ann}{ANN}{artificial neural network}
\newacronym{ask}{ASK}{amplitude-shift keying}
\newacronym[plural={AWGN}, \glsshortpluralkey={AWGN}]{awgn}{AWGN}{additive white Gaussian noise}

\newacronym{bec}{BEC}{binary erasure channel}
\newacronym{ber}{BER}{bit error rate}
\newacronym{bler}{BLER}{block error rate}
\newacronym{bpsk}{BPSK}{binary phase-shift keying}

\newacronym{cdf}{CDF}{cumulative distribution function}
\newacronym{cir}{CIR}{channel impulse response}
\newacronym{cfo}{CFO}{carrier frequency offset}
\newacronym{cfr}{CFR}{channel frequency response}
\newacronym{crlb}{CRLB}{Cramér-Rao Lower Bound}
\newacronym{csi}{CSI}{channel state information}
\newacronym{csit}{CSI\babelhyphen{nobreak}T}{channel-state information at the transmitter}
\newacronym{csir}{CSI\babelhyphen{nobreak}R}{channel-state information at the receiver}

\newacronym{dft}{DFT}{discrete Fourier transform}

\newacronym{ecc}{ECC}{error-correcting code}
\newacronym{ecdf}{ECDF}{empirical distribution function}
\newacronym{ee}{EE}{energy efficiency}

\newacronym{ff}{FF}{feed-forward}
\newacronym{ffnn}{FF-NN}{feed-forward neural network}
\newacronym{fsk}{FSK}{frequency-shift keying}

\newacronym{gm}{GM}{Gaussian mixture}

\newacronym{hfim}{HFIM}{hybrid Fisher information matrix}

\newacronym{iid}{i.i.d.}{independent and identically distributed}
\newacronym{il}{IL}{information leakage}
\newacronym{iot}{IoT}{internet of things}
\newacronym{isac}{ISAC}{integrated sensing and communications}

\newacronym{jcas}{JCAS}{joint communications and sensing}

\newacronym{lb}{LB}{lower bound}
\newacronym{los}{LoS}{line-of-sight}

\newacronym{mac}{MAC}{multiple access channel}
\newacronym{map}{MAP}{maximum a posteriori}
\newacronym{mc}{MC}{Monte Carlo}
\newacronym{mimo}{MIMO}{multiple-input multiple-output}
\newacronym{miso}{MISO}{multiple-input single-output}
\newacronym{ml}{ML}{machine learning}
\newacronym{mmwave}{mmWave}{millimeter wave}
\newacronym{mop}{MOP}{multi-objective programming problem}
\newacronym{mrc}{MRC}{maximum ratio combining}
\newacronym{msc}{MSC}{modulation and coding scheme}
\newacronym{mse}{MSE}{mean squared error}
\newacronym{mle}{MLE}{maximum likelihood estimator}
\newacronym{nlos}{NLoS}{non-line-of-sight}
\newacronym{nn}{NN}{neural network}
\newacronym{nve}{NVE}{normalized validation error}

\newacronym{ofdm}{OFDM}{orthogonal frequency-division multiplexing}

\newacronym{pdf}{PDF}{probability density function}
\newacronym{pll}{PLL}{phase-locked loop}
\newacronym{pslr}{PSLR}{peak-to-sidelobe ratio}
\newacronym{pwc}{PWC}{polar wiretap code}

\newacronym{qam}{QAM}{quadrature amplitude modulation}

\newacronym{ra}{RA}{rearrangement algorithm}
\newacronym{rbf}{RBF}{radial basis function}
\newacronym{rcs}{RCS}{radar cross section}
\newacronym{relu}{ReLU}{rectified linear unit}
\newacronym{ris}{RIS}{reconfigurable intelligent surface}
\newacronym{rnn}{RNN}{recurrent neural network}

\newacronym{sgd}{SGD}{stochastic gradient descent}
\newacronym{sgp}{SGP}{secure goodput}
\newacronym{simo}{SIMO}{single-input multiple-output}
\newacronym{sinr}{SINR}{signal-to-interference-plus-noise ratio}
\newacronym{siso}{SISO}{single-input single-output}
\newacronym{snr}{SNR}{signal-to-noise ratio}
\newacronym{svm}{SVM}{support vector machine}

\newacronym{to}{TO}{timing offset}
\newacronym{tvd}{TVD}{total variation distance}

\newacronym{uav}{UAV}{unmanned aerial vehicle}
\newacronym{ub}{UB}{upper bound}
\newacronym{urllc}{URLLC}{ultra-reliable low latency communication}

\newacronym{v2v}{V2V}{vehicle-to-vehicle}
\newacronym{v2x}{V2X}{vehicle-to-everything}

\newacronym{zoc}{ZOC}{zero-outage capacity}
\setacronymstyle{long-short}
\glsdisablehyper

\definecolor{plot0}{HTML}{004488}
\definecolor{plot1}{HTML}{DDAA33}
\definecolor{plot2}{HTML}{BB5566}
\definecolor{plot3}{HTML}{000000}
\definecolor{plot4}{HTML}{AAAAAA}

\DeclarePairedDelimiter{\ceil}{\lceil}{\rceil}

\newcommand*{\imag}{\ensuremath{\mathrm{j}}}
\newcommand*{\e}{\ensuremath{\mathrm{e}}}

\DeclareMathOperator*{\diag}{diag}

\pgfplotsset{compat=newest}
\pgfplotscreateplotcyclelist{lineplot cycle}{ %
	{plot0, mark=*, very thick, mark options=solid},
	{plot1, mark=triangle*, very thick, mark options=solid},
	{plot2, mark=square*, very thick, mark options=solid},
	{plot3, mark=diamond*, very thick, mark options=solid},
	{plot4, mark=pentagon*, very thick, mark options=solid},
}

\pgfplotsset{%
	betterplot/.style={
    width=.93\linewidth,
    height=.27\textheight,
    xlabel near ticks,
    ylabel near ticks,
    cycle list name=lineplot cycle,
    mark options=solid,
    xmajorgrids=true,
    xminorgrids=true,
		ymajorgrids=true,
    grid style={line width=.1pt, draw=gray!20},
    major grid style={line width=.25pt,draw=gray!30},
    legend cell align=left,
    legend style = {
      /tikz/every even column/.append style={column sep=0.33cm}
    },
	},
}

\usetikzlibrary{positioning,calc,external}
\newcommand{\todo}[2][]{\ignorespaces\leavevmode
	\if\relax\detokenize{#1}\relax
	{\color{red}[TODO: #2]}%
	\else
	{\color{red}[TODO (#1): #2]}%
	\fi
}

\definecolor{change}{HTML}{0096b8}

\theoremstyle{plain}% default  

\theoremstyle{definition}
\newtheorem*{prob*}{Problem Statement}

\theoremstyle{remark}

\newtheorem*{rem*}{Remark}

\newtheoremstyle{example}{\topsep}{\topsep}{}{}{\itshape}{.}{ }{}
\theoremstyle{example}

\newtheorem*{example*}{Example}

\addto\extrasenglish{%

}

\IfPackageLoadedTF{titlesec}{%
	\ifCLASSOPTIONconference%
	\titlespacing{\section}{0pt}{1.5ex plus 1.5ex minus 0.5ex}{0.7ex plus 1ex minus 0ex} %conference
	\titlespacing{\subsection}{0pt}{1.5ex plus 1.5ex minus 0.5ex}{0.7ex plus .5ex minus 0ex} %conference
	\else
	\titlespacing{\section}{0pt}{3.0ex plus 1.5ex minus 1.5ex}{0.7ex plus 1ex minus 0ex} %journal
	\titlespacing{\subsection}{0pt}{3.5ex plus 1.5ex minus 1.5ex}{0.7ex plus .5ex minus 0ex} %journal
	\fi
	
	\def\thesubsubsectiondis{\arabic{subsubsection})}
	\def\theparagraphdis{\alph{paragraph})}
	\titleformat{\subsubsection}[runin]{\normalfont\normalsize\itshape}{\thesubsubsectiondis}{.5em}{}[:]
	\titlespacing*{\subsubsection}{\parindent}{0ex plus 0.1ex minus 0.1ex}{1ex}
	\titleformat{\paragraph}[runin]{\normalfont\normalsize\itshape}{\theparagraphdis}{.5em}{}[:]
	\titlespacing*{\paragraph}{2\parindent}{0ex plus 0.1ex minus 0.1ex}{1ex}
}{}

\newcommand*{\numsc}{N}

\newcommand*{\scspacing}{\Delta f}

\newcommand{\T}{\mathrm{T}} %direct transpose
\newcommand{\symbols}{\mathcal{A}_n}
\newcommand{\freqcarrier}{f_k}
\newcommand{\po}{\phi_k}
\newcommand{\hwdist}{\theta_k}
\newcommand{\targets}{L}
\newcommand{\propdelay}{\tau_l}
\newcommand{\noisef}{W_k} %freq noise

\newcommand{\deltapo}{\Delta\po}
\newcommand{\deltahwdist}{\Delta\hwdist}

\title{Optimizing Synthetic Wideband Channels for High‑Resolution Sensing}
\author{%
	\IEEEauthorblockN{Diana P. M. Osorio, Kelvin Arana, and Karl-Ludwig Besser }
	\IEEEauthorblockA{Department of Electrical Engineering, Linköping University, Linköping, Sweden\\Email: \{diana.moya.osorio, kelvin.arana, karl-ludwig.besser\}@liu.se}\vspace{-1cm}
	
}

\begin{document}
\maketitle
\AddToShipoutPictureBG*{\AtPageLowerLeft{\put(54,15){\tiny
© 2026 IEEE. Accepted to IEEE SPAWC 2026. Personal use permitted; all other uses require IEEE permission.}}}

\begin{abstract}\noindent\boldmath
As mobile networks evolve toward supporting sensing capabilities, achieving high‑resolution sensing becomes increasingly important.
Range resolution fundamentally depends on the available signal bandwidth, but wide contiguous channels are scarce in practical systems and are further constrained by hardware cost.
An alternative is to synthesize wideband operation by coherently stitching multiple narrowband sub-bands.
In this work, we consider a framework where contiguous sub‑bands are stitched through a small frequency overlap, which is used to estimate and compensate the relative phase shifts between adjacent bands.
Importantly, accurate phase estimation is essential for maintaining coherence across the assembled bandwidth.
Therefore, this paper investigates how the required overlap influences both the achievable synthetic bandwidth and the resulting sensing quality, as reflected by the peak‑to‑sidelobe ratio of the range profile, thus highlighting the role of overlap design in enabling practical high‑resolution sensing.
\end{abstract}

\glsresetall

\section{Introduction}
\Gls{isac} is recognized as a core feature for the \gls{6g} by extending the mobile network capabilities to integrate radar-like functionalities. This allows mobile networks to detect objects and sense their surrounding environment to enable several new use cases~\cite{art:osorio2025}.
Current communications systems design is not ideal for sensing tasks.
To address this challenge, exploiting the complementary characteristics of multiple frequency bands in multiband systems can be a way to achieve high-resolution sensing while preserving communication performance as the primary design objective~\cite{art:prelcic2025}.  
For realizing \gls{isac}, channel sounding is a fundamental capability, it enables the extraction of environmental information directly from received communication signals.
By analyzing variations in the propagation channel such as multipath delays, Doppler shifts, and angular dispersion, an \gls{isac} system can sense and characterize its surroundings.
The accuracy of these sensing estimates is constrained by the instantaneous bandwidth supported by the system.
However, wideband sounding is often complex and energy inefficient, which motivates the use of sequential measurements across multiple narrow-band subchannels.
By synthesizing these measurements into an equivalent wideband response, multiband sensing can be effectively exploited without requiring fully wideband hardware~\cite{Channel_Stiching_Umit_USC_2019}.

Thus, multiband \gls{ofdm} systems can achieve very high‑resolution delay estimation by jointly exploiting multiple adjacent or separated frequency bands.
Fundamental limits on range resolution as a function of band placement and phase errors have been characterized in~\cite{art:wan2024}.
Moreover, in~\cite{Multiband_Fussion_China_2025}, the fusion of several frequency sub‑bands to form a synthetic ultrawideband echo has been introduced for range resolution, determining that the accuracy of the multiband fusion is influenced by the selection of sub-bands parameters depending on the target scattering fluctuation.
Particularly, the technique of channel stitching, widely used in channel sounding to overcome hardware bandwidth limitations by combining measurements from multiple frequency sub-bands, can also be leveraged for high‑resolution sensing~\cite{Stiching_Denmark_2023}.
In this technique, an effective stitching typically relies on an overlap region between adjacent sub‑bands to estimate and correct phase incoherence.
However, the consequences of inaccurate phase estimation, arising from insufficient overlap, and its impact on the behavior of the mainlobe and sidelobes in the resulting range profile have not been analyzed, leaving the true sensing capabilities of the stitched signal unclear.
Motivated by this gap, this paper investigates how the overlap region and \gls{snr} influence sensing performance by analyzing the ambiguity function of the synthetic signal and evaluating the optimal overlap.

\section{System Model}
We consider a monostatic \gls{siso} sensing system employing $K$~different sequential sub-bands, indexed by~${k = 1,..., K}$.
Each sub-band is probed by a single \gls{ofdm} symbol, transmitted sequentially, and is characterized by its own carrier frequency~$\freqcarrier$.

Each sub-band contains $\numsc$~subcarriers with fixed spacing~$\scspacing$.
The complex baseband equivalent of the \gls{ofdm} transmitted symbol in the $k$-th sub-band is given by
\begin{equation}
    s_k(t)
    = \sum_{n=-N/2}^{N/2-1}
      \symbols \e^{\imag 2\pi n\scspacing t},
    \qquad 0 \le t \le T,
\end{equation}
where ${\symbols\in\mathbb{C}}$~are the known preamble symbols (assumed identical across sub-bands) and ${T=1/\scspacing}$ is the \gls{ofdm} symbol duration. 

The corresponding passband waveform is~$\Re\{x_k(t)\}$, where 
\begin{equation}
    x_k(t) = s_k(t) \e^{\imag 2\pi \freqcarrier t},
\end{equation}
is the passband equivalent complex representation of the \gls{ofdm} symbol with carrier frequency~$\freqcarrier$.

When transmitting over different sub-bands, each band is affected by frequency-dependent hardware (due to antennas, RF front-end, mixers, oscillators, and \gls{pll} behavior) and channel responses.
These cause each sub-band to experience a slightly different effective impulse response.
When performing channel stitching to form a synthetic wideband channel, mismatches must be compensated to obtain a coherent wideband \gls{cir}.

The transmit signal propagates through the environment and undergoes scattering from $\targets$~targets in the scene. 
The baseband equivalent impulse response for the \gls{siso} channel in sub-band~$k$ is given by
\begin{equation}\label{eq:Channel}
    h_k(t)
    =
    \sum_{l=1}^{\targets}
        \alpha_{l,k} \e^{\imag\beta_{l,k}}
        \delta(t - \propdelay),
\end{equation}
where ${\propdelay = 2R_l/c}$~is the round-trip propagation delay associated with the $l$-th target, $R_l$~is its range, and $c$~is the speed of light. 

Each target is characterized by a complex frequency-dependent reflectivity, with amplitude~$\alpha_{l,k}$ (combining path loss, antenna gain, and \gls{rcs} magnitude) and intrinsic scattering phase~$\beta_{l,k}$.
Each sensing target is observed from a single aspect angle.
Thus, according to the radar equation~\cite{richards2010principles_Book}
\begin{equation}\label{eq:Radar_Eq}
    \alpha_{l,k}
    =
    \sqrt{
        \frac{
            P_t G_{k,\mathrm{Tx}} G_{k,\mathrm{Rx}}
            \lambda_k^2 \sigma_{l,k}
        }{
            (4\pi)^3 R_l^4
        }
    },
\end{equation}
where $P_t$~is the average transmit power, $G_{k,\mathrm{Tx}}$~and $G_{k,\mathrm{Rx}}$~are the antenna gains for sub-band~$k$, ${\lambda_k = c/f_k}$~is the wavelength, and $\sigma_{l,k}$~is the frequency-dependent \gls{rcs} of the $l$-th scatterer.

In multiband settings, phase offsets arise from oscillator and \gls{pll} re-locking when switching to a new carrier frequency, generating an unknown constant phase jump~$\po$ between sub-bands~\cite{Channel_Stiching_Umit_USC_2019}.
Additionally, phase distortion per subcarriers will be created due to hardware impairments.
\Gls{to} and \gls{cfo} can be neglected in monostatic sensing because transmitter and receiver share the same local oscillator~\cite{multicarrier_ISAC_NonIdealities_2024}.
Remaining effects from hardware impairments (antenna response, RF paths, RF I/Q imbalance) are represented by~$\hwdist$~\cite{Bistatic_ISAC_Clock_Asynchronism}.
Unlike communications, which absorb these distortions through equalization, sensing requires coherent phase across sub-bands, thus we are interested on understanding the impact of these residuals phase distortions.

Applying the \gls{dft}, the ideal \gls{cfr} for each sub-band can be expressed as
\begin{equation}
    H_k[n]=\sum_{l=1}^{\targets} \alpha_{l,k} \e^{\imag\beta_{l,k}} \e^{-\imag 2\pi (f_k + n\scspacing) \propdelay}\,.
\end{equation}
The received signal, downconverted in frequency domain affected by phase distortions, can be expressed as
\begin{equation}
   Y_k[n]=H_k[n]S_k[n]\e^{\imag\po}  \e^{\imag\hwdist[n]}  + \noisef[n]
\end{equation}
where ${\noisef[n]\sim\mathcal{CN}(0,\sigma_W^2)}$.

As the interest is in the feasibility of creating a synthetic wide channel, \gls{cfr} can be estimated through elementwise division of the Rx symbols and the known Tx ones as
\begin{equation}
    \tilde{H}_k[n]= \frac{Y_k[n]}{S_k[n]}= H_k[n] \e^{\imag\po}\e^{\imag\hwdist[n]}  + \tilde{W}_k[n],
\end{equation}
where ${\tilde{W}_k[n] = \noisef[n]/S_k[n]}$.

\subsection{Bandwidth Overlap} 
Stitching requires an overlap region because phase differences between sub-bands must be estimated at common frequency points.
Herein, we assume that the underlying propagation channel is identical over this region if the channel remains static during the sequential measurements and the scattering response varies slowly with frequency, so that ${H_k[n] \approx H_{k+1}[n]}$ on the overlap.
Therefore, discrepancies observed in their frequency responses within the shared spectrum can be attributed to hardware-induced distortions, as described in the previous subsection.
The overlap region is therefore essential for estimating and compensating these mismatches, enabling coherent wideband-channel reconstruction.

Consider two adjacent sub-bands with center frequencies~${f_k<f_{k+1}}$, each having bandwidth~$B$.
To create an overlap of width~$B_{\mathrm{\Omega}}$, the second center frequency is positioned at~${f_{k+1} = f_k + B - B_{\mathrm{\Omega}}}$.
The corresponding frequency supports are~${B_k = [f_k - B/2, f_k + B/2]}$ and ${B_{k+1} = [f_{k+1} - B/2, f_{k+1} + B/2]}$.
The set of subcarrier indices (referenced to sub-band~1) whose physical frequencies fall within the overlap is $
\Omega$$ =$$ \left\{ i \in \mathbb{Z} \;\middle|\; f_{k+1} - \tfrac{B}{2} \le f_k + i\Delta_f \le f_k + \tfrac{B}{2} \right\}$
with cardinality~${N_\Omega \triangleq |\Omega| = B_{\mathrm{\Omega}} / \Delta_f}$.

\subsection{Phase Alignment} 

To create a wideband synthetic signal, phase alignment has to be applied between sub-bands.
The cross-product between adjacent sub-bands on the overlap is defined as
\begin{equation}\label{eq:zk}
        Z_k[i] \triangleq \tilde{H}_k[i]\tilde{H}_{k+1}^{*}[i], \quad i \in \Omega.
\end{equation}
A \gls{mle} is used on~$Z_k[i]$ to estimate the inter-band phase difference $\deltapo$$\triangleq$$ \po$$-$$\phi_{k+1}$ caused by hardware impairments~\cite{Channel_Stiching_Umit_USC_2019}
    \begin{equation}
        \label{eq:MLE}
            \widehat{\Delta\phi_k} = \angle\left(\sum_{i \in \Omega}Z_k[i]\right).
    \end{equation}

Thus, by expanding the cross-product, \eqref{eq:zk} can be further developed to
\begin{align}
Z_k[i] &= \left( H_k[i] \e^{\imag\phi_k} \e^{\imag\theta_k[i]} + \tilde{W}_k[i] \right) \nonumber \\
&\quad \times \left( H_{k+1}^{*}[i] \e^{-\imag\phi_{k+1}} \e^{-\imag\theta_{k+1}[i]} + \tilde{W}_{k+1}^{*}[i] \right) \nonumber \\
&\stackrel{(a)}{=} H_k[i] H_{k+1}^{*}[i] \e^{\imag(\phi_k - \phi_{k+1})} \e^{\imag(\theta_k[i] - \theta_{k+1}[i])} \nonumber \\
&\quad + H_k[i] \e^{\imag(\phi_k + \theta_k[i])} \tilde{W}_{k+1}^{*}[i] \nonumber \\
&\quad + H_{k+1}^{*}[i] \e^{-\imag(\phi_{k+1} + \theta_{k+1}[i])} \tilde{W}_k[i] \nonumber \\
&\quad + \tilde{W}_k[i] \tilde{W}_{k+1}^{*}[i] \nonumber \\
&\approx |H_k[i]|^2 \e^{\imag(\deltapo + \deltahwdist[i])} + V_k[i]
\end{align}
The second and third terms in~$(a)$ are zero-mean complex Gaussian with variance~${|H_k[i]|^2 \sigma_W^2}$ (the phase rotations preserve the noise distribution due to circular symmetry).
Since the two sub-band measurements have independent noise, these cross terms are uncorrelated, and their sum is a zero-mean complex Gaussian~${V_k[i] \sim \mathcal{CN}(0, 2|H_k[i]|^2 \sigma_W^2)}$.
The fourth term has variance~$\sigma_W^4$, which is negligible under the high-\gls{snr} assumption~${|H_k[i]|^2 \gg \sigma_W^2}$.
 
The overlap cross-products~${\{Z_k[i] : i \in \Omega\}}$ are stacked into an observation vector~${\mathbf{z}=\bigl[Z_k[1], Z_k[2], \dots, Z_k[N_\Omega]\bigr]^\T} \in \mathbb{C}^{N_\Omega \times 1}$ and the parameter vector to be characterized is~${\boldsymbol{\eta}=\bigl[\deltapo, \deltahwdist[1], \dots, \deltahwdist[N_\Omega]\bigr]^\T \in \mathbb{R}^{(N_\Omega+1) \times 1}}$ combining the deterministic inter-band phase jump~$\deltapo$ with the random per subcarrier index residuals~$\deltahwdist[i]$ with~${i \in \Omega}$.
Although the phase difference between sub-bands can be estimated using, for instance, MLE in the overlap region, the primary interest is not the estimator itself but the residual error remaining after estimation.
To this end, we consider the \gls{crlb} as the fundamental lower bound on the residual phase-alignment error arising from limited \gls{snr} and finite overlap size.
As the parameter vector combines a deterministic value~$\deltapo$ and multiple random values~$\deltahwdist[i]$, neither the classical nor the Bayesian \gls{crlb} is directly applicable, thus a hybrid \gls{crlb} is derived~\cite{VanTrees_ArrayProcessing_2004}.

The conditional likelihood of $\mathbf{z}$ is a multivariate complex Gaussian expressed as
\begin{equation}\label{eq:likelihood}
p(\mathbf{z} \mid \deltapo, \boldsymbol{\deltahwdist}) = \mathcal{CN}\bigl(\boldsymbol{\mu}(\deltapo, \boldsymbol{\deltahwdist}),\; \mathbf{C}\bigr),
\end{equation}
with mean components $\mu[i] = |H_k[i]|^2  \e^{\imag(\deltapo + \deltahwdist[i])}$ and diagonal covariance
\begin{equation}
\mathbf{C} = 2\sigma_W^2  \mathrm{diag}\!\bigl(|H_k[1]|^2, \dots, |H_k[N_\Omega]|^2 \bigr).
\end{equation}
The diagonal structure of $\mathbf{C}$ follows because the noise $V_k[i]$ is uncorrelated across subcarrier indices $i \in \Omega$.

Following the hybrid \gls{crlb} framework in~\cite{VanTrees_ArrayProcessing_2004}, the \gls{hfim} is defined as
$\mathbf{J}_H = \mathbf{J}_D + \mathbf{J}_P$, where $\mathbf{J}_D$ denotes the Fisher information obtained from the observation likelihood, while $\mathbf{J}_P$ denotes the Fisher information contributed by the prior distribution of the random parameters. Assuming $\deltahwdist[i] \sim \mathcal{N}(0, \sigma_\theta^2)$ i.i.d., as this is the aggregate effect of hardware impairments, it can be demonstrated that the prior contribution is~\cite{VanTrees_ArrayProcessing_2004}
\begin{equation}
\mathbf{J}_P = 
\begin{bmatrix}
0 & \mathbf{0}^\T \\
\mathbf{0} & \frac{1}{\sigma_\theta^2}\mathbf{I}_{N_\Omega}
\end{bmatrix}.
\end{equation}

To obtain $\mathbf{J}_D$, note that since $\mathbf{C}$ does not depend on the parameters, the Slepian-Bangs formula reduces to

\begin{equation}\label{eq:slepian_bangs}
[\mathbf{J}_D]_{p,q} = \mathbb{E}_{\boldsymbol{\deltahwdist}}\left[2\Re\left\{\dfrac{\partial \boldsymbol{\mu}^H}{\partial \boldsymbol{\eta}[p]}\mathbf{C}^{-1}\dfrac{\partial \boldsymbol{\mu}}{\partial \boldsymbol{\eta}[q]}\right\}\right].
\end{equation}

The partial derivatives of $\boldsymbol{\mu}$ with respect to the parameters can be obtained as ${\partial\boldsymbol{\mu}}/{\partial\deltapo}=\imag\boldsymbol{\mu}$, and ${{\partial\boldsymbol{\mu}}/{\partial\boldsymbol{\deltahwdist}} =\imag\diag(\boldsymbol{\mu})}$. Since $|\mu[i]|^2 = |H_k[i]|^4$ is independent of $\boldsymbol{\deltahwdist}$, the expectation operator can be removed.
Defining $\mathbf{h}\triangleq [|H_k[1]|^2, \dots, |H_k[N_\Omega]|^2]^\T$, $\mathbf{J}_D$ can be obtained as
\begin{equation}
\mathbf{J}_D = \frac{1}{\sigma_W^2}
\begin{bmatrix}
\mathbf{1}^\T\mathbf{h} & \mathbf{h}^\T \\
\mathbf{h} & \diag(\mathbf{h})
\end{bmatrix}.
\end{equation}

Then, the \gls{hfim} can be obtained as
\begin{equation}
\mathbf{J}_H = 
\begin{bmatrix}
\frac{1}{\sigma_W^2}\mathbf{1}^\T\mathbf{h} & \frac{1}{\sigma_W^2}\mathbf{h}^\T \\[3pt]
\frac{1}{\sigma_W^2}\mathbf{h} & \frac{1}{\sigma_W^2}\mathrm{diag}(\mathbf{h}) + \frac{1}{\sigma_\theta^2}\mathbf{I}_{N_\Omega}
\end{bmatrix}.
\end{equation}

To obtain the hybrid \gls{crlb} on~$\deltapo$, we compute the Schur complement of the lower-right block, $\mathbf{D} \triangleq \frac{1}{\sigma_W^2}\diag(\mathbf{h}) + \frac{1}{\sigma_\theta^2}\mathbf{I}_{N_\Omega}$, thus the resulting bound is expressed as
\begin{equation}\label{eq:schur}
\mathrm{HCRLB}(\deltapo) = \left[\frac{1}{\sigma_W^2}\mathbf{1}^\T\mathbf{h} - \frac{1}{\sigma_W^4}\mathbf{h}^\T\mathbf{D}^{-1}\mathbf{h}\right]^{-1}.
\end{equation}

Since $\mathbf{D}$ is diagonal, the quadratic form $\mathbf{h}^\T\mathbf{D}^{-1}\mathbf{h}$ reduces to
\begin{equation}
\mathbf{h}^\T\mathbf{D}^{-1}\mathbf{h} = \sum_{i=1}^{N_\Omega} \frac{|H_k[i]|^4}{d_i}, \quad d_i \triangleq \frac{|H_k[i]|^2}{\sigma_W^2} + \frac{1}{\sigma_\theta^2}.
\end{equation}

After mathematical manipulation, the hybrid \gls{crlb} can be obtained as
\begin{equation}%\label{eq:schur}
\begin{aligned}
\mathrm{HCRLB}(\deltapo) &= \left[\frac{1}{\sigma_W^2}\sum_{i=1}^{N_\Omega} |H_k[i]|^2 - \frac{1}{\sigma_W^4}\sum_{i=1}^{N_\Omega} \frac{|H_k[i]|^4}{d_i}\right]^{-1}\\
 &= \left[ \sum_{i=1}^{N_\Omega} \frac{|H_k[i]|^2}{|H_k[i]|^2\sigma_\theta^2 + \sigma_W^2}\right]^{-1}\\
 &\stackrel{(a)}{=}\frac{|H|^2\sigma_\theta^2 + \sigma_W^2}{N_\Omega |H|^2} \\
 &= \frac{\sigma_\theta^2}{N_\Omega} + \frac{\sigma_W^2}{N_\Omega |H|^2},
\end{aligned}
\end{equation}
where $(a)$ is obtained under the assumption ${|H_k[i]|^2 \approx |H|^2}$.
The variance of any unbiased estimator then satisfies $\mathrm{Var}(\widehat{\deltapo}) \geq \mathrm{HCRLB}(\deltapo)$.

\section{Synthetic Wideband Signal and Ambiguity Function}  
        
Channel stitching in the frequency domain can be interpreted as constructing a synthetic wideband signal as described in the following section.

\subsection{Synthetic Wideband Signal Construction}

After \gls{mle} estimation, the synthetic wideband signal is constructed by performing phase corrections to each sub-band and stitching them together at their respective carrier frequencies. This process can be performed sequentially, pair by pair by assuming sub-band~1 as reference. Thus, sub-band~2 is aligned by using the MLE estimate $\widehat{\deltapo}_{1,2}$, and the process continue with the $k$-th sub-band requiring the accumulated phase correction of 
\begin{equation}\label{eq:accumulated_phase}
    \widehat{\psi}_k \triangleq
    \sum_{k'=1}^{k-1} \widehat{\Delta\phi}_{k', k'+1}, \quad \text{for}\quad k \geq 2,
\end{equation}
where $\widehat{\deltapo}_{k', k'+1}$ is the pairwise MLE estimate obtained from~\eqref{eq:MLE} between adjacent sub-bands $k'$ and $k'+1$, so the compensated \gls{cfr} of sub-band~$k$ is obtained as
\begin{equation}\label{eq:cfr_corrected}
    \tilde{H}_k^{\mathrm{C}}[n] = \tilde{H}_k[n] e^{\imag \widehat{\psi}_k}.
\end{equation}
where the correction $e^{\imag \widehat{\psi}_k}$ is applied uniformly across all subcarriers of sub-band~$k$. This estimate can be expressed as $\widehat{\psi}_k = \psi_k + \psi_{e,k}$, where $\psi_{e,k}$ is the residual estimation error with variance bounded by $\mathrm{Var}(\psi_{e,k}) \geq \textstyle\sum_{k'=1}^{k-1} \mathrm{HCRLB}(\Delta\phi_{k',k'+1})$.

Therefore,~\eqref{eq:cfr_corrected} can be rewritten as
\begin{equation}\label{eq:cfr_stitched}
\begin{aligned}
    \tilde{H}_k^{\mathrm{C}}[n] 
    = H_k[n] e^{\imag \phi_1} e^{\imag \hwdist[n]} e^{\imag \psi_{e,k}} + \tilde{W}_k[n] e^{\imag \widehat{\psi}_k}.
\end{aligned}
\end{equation}
Note that the noise term $\tilde{W}_k[n] e^{\imag \widehat{\psi}_k}$ maintains the distribution $\mathcal{CN}(0, \sigma_W^2/|S_k[n]|^2)$. Also, since $e^{\imag \widehat{\psi}_k}$ is a scalar constant, it can be factored out of the inverse DFT. Therefore, the synthetic wideband signal can be formed by coherently summing the phase-compensated sub-band signals at their respective carrier frequencies as
\begin{equation}\label{eq:synsignal}
    x^{\mathrm{S}}(t) 
    = x_1(t) + \sum_{k=2}^{K} e^{\imag \psi_{e,k}} x_k^{\mathrm{I}}(t),
\end{equation}
where $x_k^{\mathrm{I}}(t) \triangleq x_k(t) e^{\imag \psi_k}$ is defined as the sub-band signal that is ideally aligned. Note that, in the overlap, the 2 sub-bands are accounted simultaneously so their contribution should be averaged to preserve a uniform spectral density.

\subsection{Ambiguity Function for the Synthetic Signal}
The \gls{af} is a two-dimensional response of a matched filter to a delayed and Doppler-shifted version of the transmitted signal, characterizing the sensing capabilities of the probing waveform. Since we synthesize a wider-band signal from multiple stitched sub-bands, we analyze the sensing capabilities of this synthetic signal. For ease of illustration of the phase-estimation error effect over the synthetic \gls{af}, we restrict the following analysis to the case of ${K=2}$. Thus, the synthetic baseband signal from~\eqref{eq:synsignal} reduces to
\begin{equation}\label{eq:syn2signals}
    x^{\mathrm{S}}(t) = x_1(t) + e^{\imag \psi_{e,2}} x_2^{\mathrm{I}}(t),
\end{equation}
where $x_2^{\mathrm{I}}(t) = x_2(t) e^{\imag \psi_2}$ is the ideally aligned sub-band signal.
Considering the assumption that the channel remains static, we focus on the zero-Doppler cut of the wideband \gls{af}, which is given by
\begin{align}
\nonumber    \chi^{\mathrm{S}}(\tau) &= \int x^{\mathrm{S}}(t) x^{\mathrm{S}*}(t-\tau) dt\\
    &= \int \left[x_1(t) + e^{\imag \psi_{e,2}} x_2^{\mathrm{I}}(t)\right] \nonumber \\
\nonumber    &\quad \times \left[x_1^*(t-\tau) + e^{-\imag \psi_{e,2}} x_2^{\mathrm{I}*}(t-\tau)\right] dt\\
     &\stackrel{(a)}{=} \chi_{11}(\tau) + e^{-\imag \psi_{e,2}} \chi_{12}(\tau) + e^{\imag \psi_{e,2}} \chi_{21}(\tau) + \chi_{22}(\tau),
\end{align}
where (a) uses the definitions $\chi_{11}(\tau) \triangleq \int x_1(t) x_1^*(t-\tau) dt$ and $\chi_{kl}(\tau) \triangleq \int x_k^{\mathrm{I}}(t) x_l^{\mathrm{I}*}(t-\tau) dt$ for $(k,l) \neq (1,1)$.

Since the \gls{af} terms~$\chi_{kl}(\tau)$ are deterministic, the expectation acts only on the phase terms. Using the characteristic function property of a zero-mean Gaussian $\psi_{e,2} \sim \mathcal{N}(0, \sigma^2_{\psi_{e,2}})$, which for a unit argument reduces to
\begin{equation}
    \mathbb{E}\!\left[e^{\pm \imag \psi_{e,2}}\right] = e^{-\sigma^2_{\psi_{e,2}}/2},
\end{equation}
where both signs yield the same attenuation factor due to the symmetry of the zero-mean Gaussian, the expected \gls{af} becomes
\begin{equation}\label{eq:af_expected}
    \mathbb{E}[\chi^{\mathrm{S}}(\tau)] = \chi_{11}(\tau) + \chi_{22}(\tau) + e^{-\sigma^2_{\psi_{e,2}}/2} [\chi_{12}(\tau) + \chi_{21}(\tau)],
\end{equation}
where $\sigma^2_{\psi_{e,2}} \geq \mathrm{HCRLB}(\Delta\phi_{1,2})$. For $K$ stitched sub-bands, the expected \gls{af} generalizes to
\begin{equation}\label{eq:af_expected_K}
    \mathbb{E}[\chi^{\mathrm{S}}(\tau)]\! =\!\! \sum_{k=1}^K \chi_{kk}(\tau) + \!\!\sum_{m=1}^{K-1} \!\sum_{n=m+1}^{K}\!\! \!\!\!e^{-\tfrac{\sigma^2_{\Delta\psi_{m,n}}}{2}} [\chi_{mn}(\tau) + \chi_{nm}(\tau)],
\end{equation}
containing $K$ self-ambiguity terms and $K(K-1)/2$ pairs of cross-ambiguity terms. Here, $\Delta\psi_{m,n} \triangleq \psi_{e,n} - \psi_{e,m}$ is the differential residual estimation error between sub-bands $m$ and $n$ (with $m < n$), whose variance reduces to
\begin{equation}\label{eq:diff_variance}
    \sigma^2_{\Delta\psi_{m,n}} = \sum_{k' = m}^{n-1} \sigma^2_{\Delta\phi_{k',k'+1}} \geq \sum_{k' = m}^{n-1} \mathrm{HCRLB}(\Delta\phi_{k',k'+1}).
\end{equation}

\subsection{Overlap Optimization for Maximum Bandwidth}

To maximize the synthetic bandwidth while preserving sensing capabilities despite phase estimation errors, we adopt the \gls{pslr} as a design metric. The \gls{pslr} measures the mainlobe-to-largest-sidelobe ratio of the synthetic \gls{af}, quantifying target resolvability (specially weak ones, e.g. drones) in the presence of interfering sidelobes from stronger reflectors. It is defined as
\begin{equation}\label{eq:pslr_def}
    \mathrm{PSLR}(N_\Omega) \triangleq \frac{|\chi^{\mathrm{S}}(0)|^2}{\max_{\tau \notin \textnormal{main lobe}} |\chi^{\mathrm{S}}(\tau)|^2}.
\end{equation}

There is a tradeoff between the achievable synthetic bandwidth, $B^{\mathrm{S}} = KB - (K-1) N_\Omega \Delta_f$, which decreases with $N_\Omega$. On the other hand, larger $N_\Omega$ tightens the hybrid \gls{crlb} and improves the \gls{pslr} by preserving the coherent gain of the cross-ambiguity terms.
\begin{equation}\label{eq:optimization}
\begin{aligned}
    &\max_{N_\Omega \in \mathbb{N}} \quad B^{\mathrm{S}} = KB - (K-1) N_\Omega \Delta_f \\
    &\text{s.t.} \quad \mathrm{PSLR}(N_\Omega) \geq \gamma, \\
    &\quad\quad\, 1 \leq N_\Omega \leq N_{\max},
\end{aligned}
\end{equation}
where $\gamma$ is the required \gls{pslr}.
Since $\mathrm{PSLR}(N_\Omega)$ is monotonically non-decreasing in $N_\Omega$, the optimum is the smallest $N_\Omega$ satisfying the constraint, efficiently found via bisection search.

\section{Performance Validation}
We illustrate the stitching performance for different parameters in this section.
We consider the 5G~NR numerology~1 configuration with \qty{30}{\kHz}~subcarrier spacing and \num{612}~subcarriers per band, which gives an effective bandwidth of around~\qty{18.36}{\MHz}.
The source code to reproduce all shown simulation results can be found at~\cite{BesserGithub}.
%For larger overlap ratios, the overlap regions of more than two sub-bands start to intersect, which violates the two-band overlap assumption used in the phase-alignment and ambiguity-function modeling.

\begin{figure}
    \centering
    \begin{tikzpicture}% table
	\begin{axis}[
		betterplot,
		height=.25\textheight,
		xlabel={Range [$\unit{\m}$]},
		ylabel={Ambiguity Function [$\unit{\dB}$]},
		xmin=-15,
		xmax=15,
		ymin=-25,
		ymax=1,
        legend pos = north east,
		legend style={
			font=\small,
			align=left,
			%anchor=south east,
			%at={(.8,.1)},
		},
		]
		\pgfplotstableread{data/results-af-o0.40-K4-S5.dat}\ta

		\addplot+[mark repeat=20] table[x=range,y={perfectStitch}] {\ta};
		\addlegendentry{Perfect St.}
        
		\addplot+[mark repeat=20] table[x=range,y={crlb}] {\ta};
		\addlegendentry{CRLB}
        
		\addplot+[mark repeat=20] table[x=range,y={uncompensated}] {\ta};
		\addlegendentry{Uncomp.}
        
		\addplot+[mark repeat=20] table[x=range,y={singleBand}] {\ta};
		\addlegendentry{Single Band}
	\end{axis}
\end{tikzpicture}
    \caption{Ambiguity functions of synthetic wideband signals with perfect stitching (no phase errors), phase errors following the \gls{crlb}, and no phase compensation of ${K=4}$~sub-bands with \qty{40}{\percent}~overlap at \qty{5}{\dB}~SNR.
    For comparison, a single band signal is shown.}
    \label{fig:ambiguity-functions}
\end{figure}
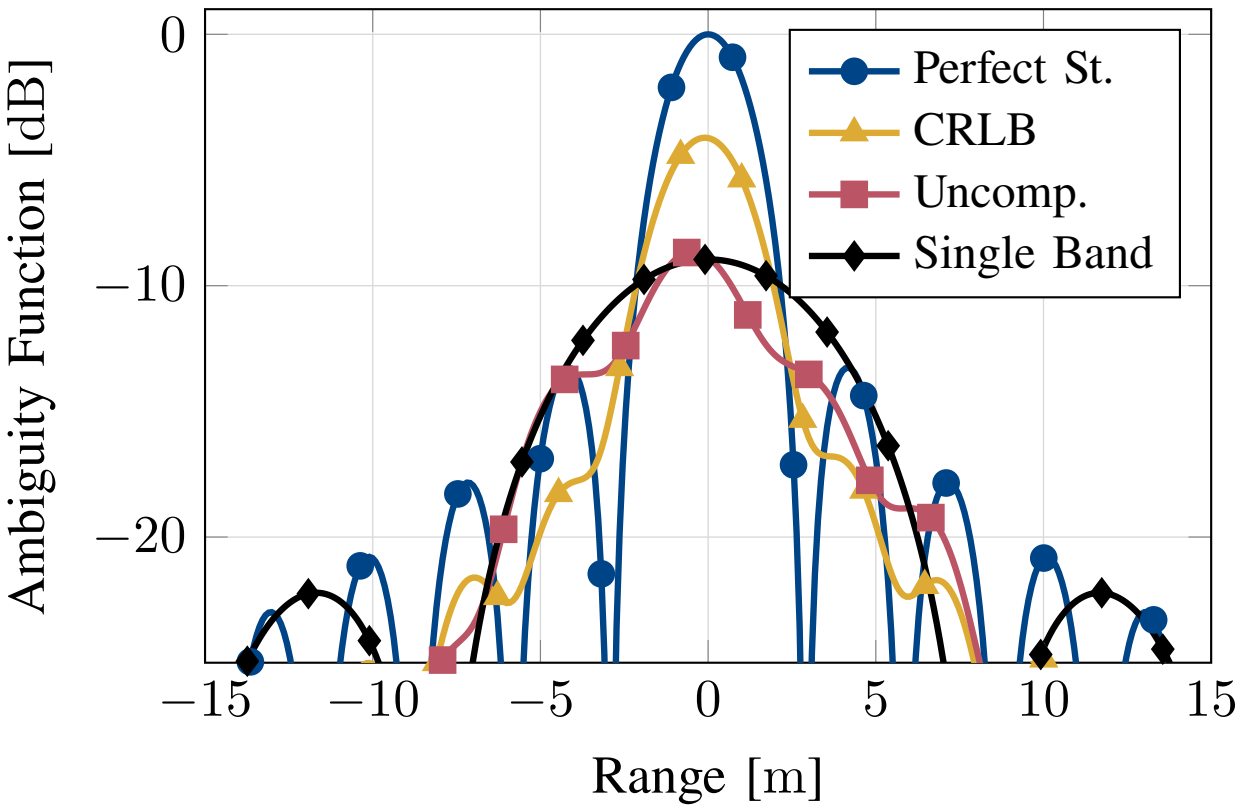

First, we show the \glspl{af} for stitching ${K=4}$~sub-bands with \qty{40}{\percent}~overlap at \qty{5}{\dB}~\gls{snr} in \autoref{fig:ambiguity-functions}.
In particular, we show the cases of perfect stitching (no phase errors), no phase error compensation (phase errors are uniformly distributed over~$[0, 2\pi]$), and the \gls{crlb}.
As a baseline, we additionally show the \gls{af} for a single band.
Since the perfect stitching behaves like a single band with a wider bandwidth, its \gls{pslr} is equal to the ideal value of around \qty{13.26}{\dB}.
The \gls{crlb} also has a pronounced peak with a slightly lower \gls{pslr} of around~\qty{11.48}{\dB}.
In contrast, the synthetic signal without any phase compensation has a less sharp peak with a significantly lower \gls{pslr} of around~\qty{4.69}{\dB}.

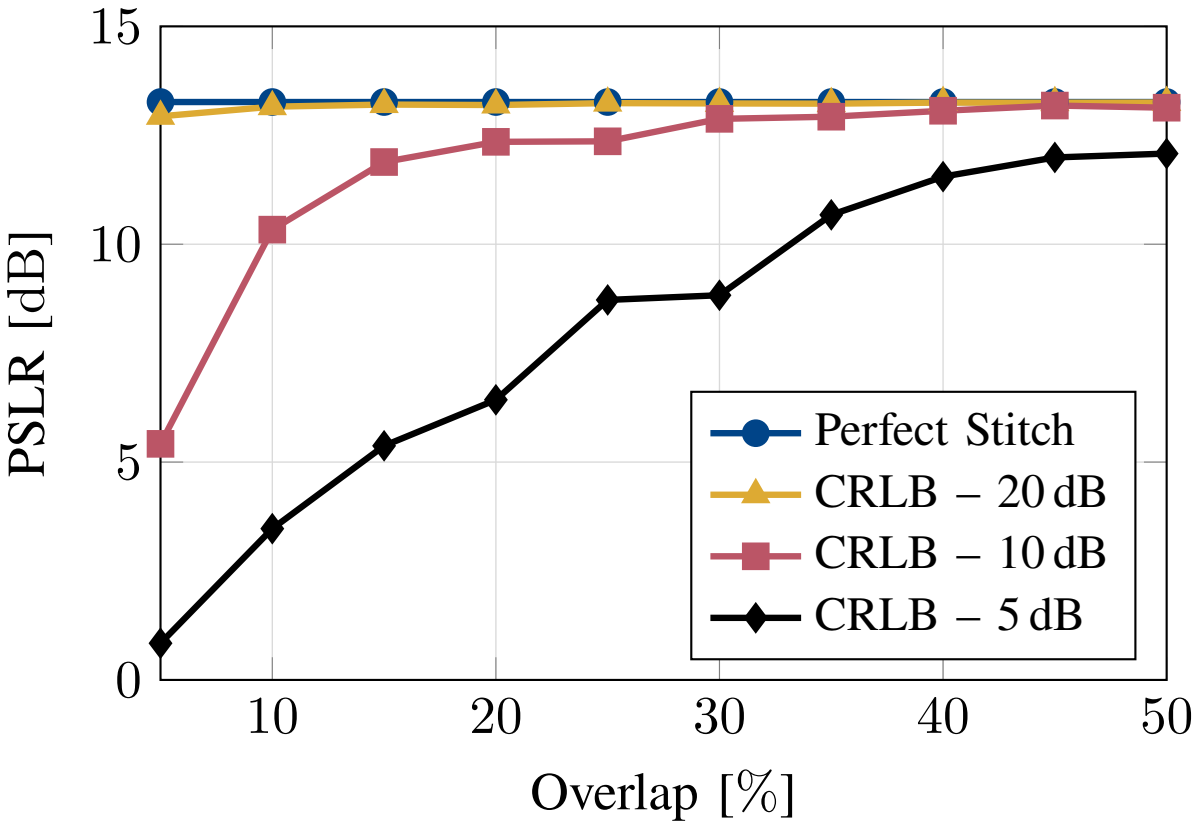
\begin{figure}
    \centering
    \begin{tikzpicture}% table
	\begin{axis}[
		betterplot,
		height=.25\textheight,
		xlabel={Overlap [$\unit{\percent}$]},
		ylabel={\Gls{pslr} [$\unit{\dB}$]},
		xmin=5,
		xmax=50,
		ymin=0,
		ymax=15,
        legend pos = south east,
		legend style={
			font=\small,
			align=left,
			%anchor=south east,
			%at={(.8,.1)},
		},
		]
		\pgfplotstableread{data/results-pslr-K4.dat}\ta

		\addplot+[] table[x=overlap,y={perfectStitching}] {\ta};
		\addlegendentry{Perfect Stitch}
        
		\addplot+[] table[x=overlap,y={crlb20}] {\ta};
		\addlegendentry{CRLB -- \qty{20}{\dB}}
        
		\addplot+[] table[x=overlap,y={crlb10}] {\ta};
		\addlegendentry{CRLB -- \qty{10}{\dB}}
        
		\addplot+[] table[x=overlap,y={crlb5}] {\ta};
		\addlegendentry{CRLB -- \qty{5}{\dB}}
	\end{axis}
\end{tikzpicture}
    \caption{\Gls{pslr} over the overlap for ${K=4}$~sub-bands.
    Besides perfect stitching (no phase errors), the \gls{crlb} is shown for different \gls{snr} values.}
    \label{fig:pslr-overlap}
\end{figure}

Next, we show the \gls{pslr} of the \gls{crlb} over the overlap for different \gls{snr} values in \autoref{fig:pslr-overlap}.
The perfect stitching is again shown as an upper bound on the performance with a \gls{pslr} of around \qty{13.3}{\dB}.
For high \gls{snr}, the \gls{crlb} almost achieves this upper bound, even for small overlaps of less than~\qty{10}{\percent}.
This performance drops significantly for lower \gls{snr} values, especially for small overlaps.

This result can be used to directly solve~\eqref{eq:optimization}.
If the target \gls{pslr}~$\gamma$ is \qty{10}{\dB}, it can be seen from \autoref{fig:pslr-overlap} that an overlap of at least~\qty{10}{\percent} is required at an \gls{snr} of \qty{10}{\dB}, whereas at least~\qty{33}{\percent} are required at an \gls{snr} of \qty{5}{\dB}.
Minimizing the overlap directly maximizes the overall bandwidth objective~$B^{\mathrm{S}}$ in~\eqref{eq:optimization}.
The minimum overlap can then be directly translated to the number of overlapping subcarriers~$N_{\Omega}$, e.g., at an \gls{snr} of~\qty{5}{\dB} with the aforementioned parameters, the solution to~\eqref{eq:optimization} would be~${N_{\Omega}=\ceil{0.33 \cdot 612} = 202}$.

\section{Conclusion}\label{sec:conclusion}
In this work, we have studied the impact of phase errors on the synthesis of a wider bandwidth obtained by stitching signals from different frequency sub-bands.
We have proposed an optimization framework that maximizes the synthetic bandwidth while maintaining a desired level of \gls{pslr}, reflecting the target resolvability requirement.
To this end, we have used the hybrid \gls{crlb} as a metric for the residual phase-alignment error, and related the desired \gls{pslr} to the overlap size required for its estimation.
For a numerical example based on the 5G~NR numerology~1 configuration, our results show that an overlap of at least~\qty{10}{\percent} is required to achieve a \gls{pslr} of~\qty{10}{\dB} at an \gls{snr} of~\qty{10}{\dB}, while~\qty{33}{\percent} is required at an \gls{snr} of~\qty{5}{\dB}.
Therefore, this work demonstrates the fundamental tradeoff between overlap size, synthetic bandwidth, and achievable sensing resolution, which becomes critical at lower \gls{snr}.

\section{Acknowledgement}

This work has been partially supported by ELLIIT, through the project HIGH-SENSE, and by Security Link.

\printbibliography[heading=bibintoc]
\end{document}